\documentclass[opre,nonblindrev]{informs3}

\OneAndAHalfSpacedXI
\usepackage[noend]{algpseudocode}
\usepackage[utf8]{inputenc}
\usepackage{amsmath,amssymb,mathtools}
\usepackage{newunicodechar}
\usepackage{enumitem}
\usepackage{needspace}

\newunicodechar{，}{,}
\usepackage{algorithm}
\floatname{algorithm}{Procedure}
\usepackage{booktabs,tabularx}
\usepackage{microtype}
\usepackage{natbib}
 \bibpunct[, ]{(}{)}{,}{a}{}{,}%
 \def\bibfont{\small}%

\usepackage[colorlinks=true,
            citecolor=blue,
            linkcolor=blue,
            urlcolor=blue]{hyperref}
\usepackage{tikz}
\usepackage{graphicx}
\usepackage{booktabs}
\usepackage{multirow}
\usetikzlibrary{arrows.meta}

\definecolor{bracketInk}{HTML}{222B37}
\definecolor{bracketGray}{HTML}{707985}
\definecolor{bracketBlue}{HTML}{185B91}
\definecolor{bracketPale}{HTML}{EAF3FA}
\definecolor{bracketCard}{HTML}{F8FBFD}
\definecolor{bracketBorder}{HTML}{B7CDDD}

\TheoremsNumberedThrough
\EquationsNumberedThrough

\begin{document}

\RUNAUTHOR{Huang, Jiang, and Zhong}
\RUNTITLE{Sample Reuse in FBKT, SH, and KT}

\TITLE{Reusing Samples for the Knockout-Tournament-Type Ranking and Selection Procedures}

\ARTICLEAUTHORS{%
  \AUTHOR{Song Huang\footnotemark[1]}
  \AFF{School of Management, Harbin Institute of Technology, Harbin 150001, China,
  \EMAIL{23b910018@stu.hit.edu.cn}}
  \AUTHOR{Ying Zhong\footnotemark[1]}
  \AFF{School of Economics and Management, University of Electronic Science and
  Technology of China, Chengdu 611731, China, \EMAIL{yzhong4@uestc.edu.cn}}
  \AUTHOR{Guangxin Jiang\footnotemark[2]}
  \footnotetext[1]{Equally contributed.}
  \footnotetext[2]{Corresponding author}
  \AFF{School of Management, Harbin Institute of Technology, Harbin 150001, China,
  \EMAIL{gxjiang@hit.edu.cn}}
}

\ABSTRACT{%
Ranking and selection (R\&S) concerns selecting the best alternative from a finite set of alternatives, where the means are unknown and can only be estimated by conducting simulation experiments. For large-scale R\&S problems, knockout-tournament (KT)-type procedures are well known because they achieve sample-rate optimality, an important measure of a procedure's efficiency in solving large-scale problems. However, these procedures suffer from a major drawback. Specifically, existing KT-type procedures conduct the selection in a round-wise manner and exclude the samples collected in earlier rounds from subsequent elimination comparisons, which can lead to a substantial waste of sampling effort. This is because their selection error control is provided only for the single realized opponent faced by the best alternative in each round, and reusing historical samples would introduce selection bias and conditional dependence. We resolve this issue by extending the selection error control from the single realized opponent to the entire set of potential opponents of the best alternative in each round, so that the selection error control holds against every potential opponent, independent of which opponent is realized. Building on this idea, we develop the sample-reuse fixed-precision KT (SR-FPKT) procedure and the sample-reuse fixed-budget KT (SR-FBKT) procedure for the fixed-precision formulation and the fixed-budget formulation, respectively. We prove that both procedures preserve sample-rate optimality despite reusing historical samples, and establish tighter theoretical performance bounds than their non-reusing counterparts. Comprehensive numerical experiments confirm that the proposed procedures are highly competitive in practice.}

\KEYWORDS{ranking and selection; sample reuse; knockout tournament; sample optimality}

\maketitle

\section{Introduction}
\label{sec:introduction}

Ranking and selection (R\&S) is a fundamental research problem in simulation optimization. The problem concerns selecting the best alternative, i.e., the alternative with the largest (smallest) mean performance or other summary measure, from a finite set of alternatives. Specifically, the means of the alternatives are unknown and can only be estimated by conducting simulation experiments and observing the random outputs. When solving the R\&S problem, the central issue is to design statistical sampling procedures that allocate samples (simulation observations) to different alternatives so that the probability of correctly selecting the best alternative, i.e., the probability of correct selection (PCS), can be as high as possible. Because the simulation outputs are random, it is impossible to achieve a PCS of one for any finite sampling budget. To address this issue, two types of formulations have been adopted in developing procedures to solve the problem. One is the fixed-precision formulation. For fixed-precision procedures, the primary goal is to select the best alternative with a prescribed probability guarantee while using as few samples as possible \citep{rinott1978two,kim2001fully}. The other is the fixed-budget formulation. For fixed-budget procedures, given a fixed total sampling budget, the aim is to find a sample allocation rule that maximizes PCS once the sampling budget is exhausted \citep{chen2000simulation,chick2001new,glynn2004large,frazier2008knowledge}. A large number of procedures have been designed so far. We refer readers to \citet{chen2015ranking} and \citet{hong2021review} for comprehensive reviews of the literature.

Traditionally, R\&S procedures are designed to solve relatively small-scale problems, for example, the number of alternatives $k\le 1, 000$. In recent years, growing practical demand has motivated substantial research on procedures for large-scale R\&S problems \citep{luo2015fully,hunter2017parallel,ni2017efficient,zhong2022knockout,hong2022solving,pei2024parallel}. When developing procedures to solve the large-scale R\&S problems, an important measure of a procedure’s efficiency is its \emph{sample rate}. The sample rate is the order at which the total sample size grows with $k$ so as to ensure a meaningful PCS asymptotically. Under the fixed-precision formulation, it describes the growth rate of the expected total sample size needed to guarantee a prescribed PCS \citep{zhong2022knockout}. Under the fixed-budget formulation, it describes the minimum growth rate of the total sampling budget needed to keep nonzero PCS as $k$ increases \citep{hong2022solving}. Technically, the lower the sample rate, the better the procedure in solving large-scale problems. For the fixed-precision formulation, \citet{zhong2022knockout} establish that the lower bound on the sample rate is linear in $k$; for the fixed-budget formulation, \citet{hong2022solving} establish the same linear lower bound. In this paper, we refer to a procedure that achieves a linear sample rate as \emph{sample-rate optimal} (or as achieving \emph{sample-rate optimality}).

So far, several procedures have been proposed to achieve sample-rate optimality under both formulations. Among them, the knockout-tournament (KT)-type procedures are well-known ones. These procedures share a similar selection structure. Specifically, the procedures proceed in a round-wise manner. In each round, the surviving alternatives are paired, and a match is conducted between each pair. The winner advances to the next round, while the loser is eliminated. This process continues until only one alternative remains, which is selected as the best. The KT-type procedures proposed in \citet{zhong2022knockout} and \citet{hong2022solving} are two prominent examples, the former designed for the fixed-precision formulation and the latter for the fixed-budget formulation. For clarity, we refer to these two procedures as the fixed-precision KT procedure (FPKT) and the fixed-budget KT procedure (FBKT), respectively. The main difference between the FPKT and FBKT procedures lies in how each match is conducted. The FPKT procedure conducts each match by invoking an existing fixed-precision procedure, specifically the fully sequential KN procedure of \citet{kim2001fully}. By properly allocating the allowable probability of incorrect selection (PICS) across rounds, it controls the probability that the best alternative is eliminated, delivers the prescribed PCS, and achieves sample-rate optimality under the fixed-precision formulation. For the FBKT procedure, the total sampling budget is allocated in advance across rounds and matches. When conducting a match, the procedure draws an equal number of samples for the two alternatives according to the pre-allocated budget, and then compares them based on their sample means. As long as the sampling budget is properly allocated, the FBKT procedure also achieves sample-rate optimality under the fixed-budget formulation. Owing to their sample-rate optimality and simple round-wise selection structure, the KT-type procedures have demonstrated strong capability in solving large-scale R\&S problems.

Despite these desirable properties, the KT-type procedures still suffer from a significant limitation in their use of samples, both theoretically and practically. Specifically, to ensure the correctness of the final selection, for a KT-type procedure, the samples collected in earlier rounds are completely excluded from subsequent elimination comparisons, which can lead to a substantial waste of sampling effort. Dropping these historical samples inevitably degrades the efficiency of the procedures when the sampling budget is tight or each simulation sample is computationally expensive. Due to such efficiency loss, these procedures may only exhibit their sample-rate superiority when $k$ is extremely large. This severely limits their performance in practice. Several recent studies have attempted to mitigate this issue. \citet{zhong2025reference}, for example, use historical samples in each round to identify a reference alternative, and then use this reference alternative to speed up the comparisons between alternatives in a match. Similarly, to make better use of historical samples, \citet{hong2022solving} propose a seeding method that uses these samples to pair the alternatives in each round. In these procedures, however, conducting a match still rely solely on newly generated samples. This motivates a fundamental question of whether, for a KT-type procedure, samples collected in earlier rounds can be reused directly in subsequent elimination comparisons and still achieve sample-rate optimality.

The main reason why a KT-type procedure cannot reuse historical samples is that its selection error control is provided only for the single realized opponent faced by the best alternative in each round. That is, conditioned on the realized opponent, the procedure is required to control the probability of falsely eliminating the true best alternative. Historical samples have already been used to determine the winners of previous rounds, which in turn determine how the surviving alternatives are paired in the current round. Reusing these samples directly in a new match would therefore introduce selection bias and conditional dependence. In this paper, we resolve this issue by extending the selection error control from the single realized opponent to the entire set of potential opponents of the best alternative in each round, so that the selection error control holds against every potential opponent, independent of which opponent is realized. Specifically, we develop the sample-reuse FPKT (SR-FPKT) procedure and the sample-reuse FBKT (SR-FBKT) procedure based on the FPKT procedure for the fixed-precision formulation and the FBKT procedure for the fixed-budget formulation, respectively. For the SR-FPKT procedure, after allocating the allowable PICS across rounds, we further divide this probability equally among all potential opponents that the best alternative may face in a round. When invoking the KN procedure to conduct a match, we require that the probability of incorrectly eliminating the best alternative be no larger than this divided probability. For the SR-FBKT procedure, when deciding the sample allocation rule and analyzing the probability that the best alternative is eliminated in a round, we consider separately its probability of being eliminated by each of its potential opponents, and then aggregate these probabilities into an overall elimination probability. As a result, in any match in any round, both procedures can reuse the samples collected in earlier rounds. It is also worth noting that, when extending the selection error control to all potential opponents, keeping the number of such opponents as small as possible is important for the procedures' efficiency. For both procedures, we therefore pre-specify the entire tournament bracket, i.e., the pairing of alternatives in every round, at the beginning of the procedure.

We prove that both the SR-FPKT and SR-FBKT procedures preserve sample-rate optimality despite reusing historical samples. Moreover, we demonstrate the advantages of sample reuse through tighter theoretical performance bounds. Specifically, under the fixed-precision formulation, we establish a smaller linear upper bound on the expected total sample size for the SR-FPKT procedure than for the FPKT procedure; thus, the same prescribed PCS guarantee is achieved with a smaller upper bound on the expected sampling effort. Under the fixed-budget formulation, we compare the SR-FBKT and FBKT procedures under the same total sampling budget and allocation rule, and show that, under mild conditions, the PCS lower bound provided by the SR-FBKT procedure exceeds that of the FBKT procedure. Finally, comprehensive numerical experiments confirm that the proposed procedures are highly competitive in practice.

The remainder of the paper is organized as follows. In Section \ref{sec2:problem_formulation} we describe the problem formulation. Section \ref{sec3:SR-FPKT} and Section \ref{sec4:SR-FBKT} present the SR-FPKT procedure and the SR-FBKT procedure, respectively, together with their theoretical analyses. Section \ref{sec5:numerical_experiments} contains numerical experiments, and Section \ref{sec6:conclusion} concludes the paper.

\section{Problem Formulation}
\label{sec2:problem_formulation}
This section formulates the R\&S problem we aim to solve. Suppose that there are in total $k\ge2$ alternatives at the beginning of the selection process, indexed by $\mathcal K=\{1,\ldots,k\}$. Each alternative $i\in\mathcal K$ generates independent and identically distributed (i.i.d.) samples from a normal distribution with unknown mean $\mu_i$ and unknown variance $\sigma_i^2$. For each \(i\in\mathcal{K}\), let \(X_{i,\ell}\) denote the \(\ell\)-th sample generated from alternative \(i\) during the entire selection process, and let \(\mathcal{H}_i=(X_{i,1},X_{i,2},\dots)\) denote the historical samples of alternative \(i\), which is updated with each newly generated sample during the selection process. We assume that the variances of the alternatives are uniformly bounded, i.e., \(\sigma_i^2\le\bar{\sigma}^2\) for all \(i\in\mathcal{K}\) and some constant \(\bar{\sigma}^2\). For any two alternatives \(i\ne j\), let \(\sigma_{ij}^2=\operatorname{Var}(X_{i,\ell}-X_{j,\ell})\) denote the variance of the difference between their samples. Since the variances of the alternatives are uniformly bounded, the variance of the difference between any two alternatives is also bounded. Let \(\sigma_{upper}^2\) denote a uniform upper bound on these variances, i.e., \(\sigma_{ij}^2\le\sigma_{upper}^2\) for all \(i\ne j\). %Since the variances of the alternatives are uniformly bounded, the variance of the difference between any two alternatives is also bounded. We define $\sigma_{upper}^2$ as the uniform upper bound on these variances, i.e., $\text{Var}(X_{i,\ell}-X_{j,\ell})\le \sigma_{upper}^2$ for all $i\ne j$ and $\ell=1,2,\ldots$.
%Consequently, The variance of the difference between any two alternatives is also upper bounded by a constant $\sigma_{\mathrm{upper}}^2$, that is, $\operatorname{Var}(X_{i,\ell}-X_{j,\ell}) \le \sigma_{\mathrm{upper}}^2$ for all $i,j \in \mathcal K$ and $i\neq j$. 
We allow the samples generated by different alternatives to be correlated, so that common random numbers (CRNs) can be used. Let $\bar X_i(n)=\sum_{\ell=1}^{n} X_{i,\ell}/n$ denote the sample mean of the first $n\ge1$ samples from alternative $i$. Without loss of generality, we assume that $\mu_1\le\cdots \le \mu_{k-1} < \mu_k$ and alternative $k$ is the unique best alternative.  Our goal is to identify which alternative is alternative $k$ by allocating samples to the alternatives and making the final selection based on the observed random outputs. To solve the problem, in this paper, we develop procedures under both fixed-precision and fixed-budget formulations.

To correctly select the alternative $k$, the fixed-precision procedures aim to deliver a PCS with at least a prescribed probability $1-\alpha$, that is，
\begin{equation*}
    \text{PCS}=\Pr \{\text{select the alternative } k \} \ge 1-\alpha,
\end{equation*}
where $\alpha$ ($0<\alpha< 1-1/k$) is the allowable PICS and prescribed by the user. The efficiency of a fixed-precision procedure is commonly measured by the expected total number of samples collected from all alternatives when the procedure stops. 
In contrast, fixed-budget procedures seek a sample allocation rule to maximize the PCS under a fixed total sampling budget $N$, that is，
\begin{eqnarray*}
    \max && \text{PCS}=\Pr \{\text{select the alternative } k \}\\
    s.t. && n_1 + n_2 + \dots + n_k= N,
\end{eqnarray*}
where $n_i$ denotes the total number of samples collected from alternative $i$ when the procedure stops. For a given sampling budget $N$, the higher the PCS, the better the fixed-budget procedure.

Following the convention in the R\&S literature, we make the following assumption throughout this paper.
\begin{assumption}\label{assumption1:IZ}
There exist a constant $\delta>0$, independent of $k$, such that $\mu_k-\mu_{k-1}\ge\delta$.
\end{assumption}
In Assumption~\ref{assumption1:IZ}, $\delta$ is the indifference-zone (IZ) parameter, which quantifies the smallest difference in means that the procedure is required to detect. For fixed-precision procedures, 
$\delta$ is assumed to be known, and its value must be specified in the procedure; this corresponds to the traditional IZ assumption. For fixed-budget procedures, however, we require only the existence of $\delta$; its value need not be known or specified.

\section{The SR-FPKT Procedure}
\label{sec3:SR-FPKT}
In this section, we first briefly review the FPKT procedure. We then present the SR-FPKT procedure and highlight the differences between the two procedures. Finally, we establish the statistical validity of the SR-FPKT procedure and examine its efficiency.
\subsection{The Procedure}
The FPKT procedure proceeds in a round-wise manner. In each round of the selection,  the procedure first randomly pairs the surviving alternatives and then conducts a match between each pair by invoking the fully sequential KN procedure. The winner advances to the next round, while the loser is eliminated. The procedure continues until only one alternative remains, which is selected as the best. It involves \(k-1\) matches in total, and after at most \(\lceil\log_2 k\rceil\) rounds the best alternative is selected; equivalently, the best alternative needs to win at most \(\lceil\log_2 k\rceil\) matches. To deliver the prescribed PCS, the FPKT procedure allocates the allowable PICS $\alpha$ across rounds by assigning $\alpha_r=\alpha/2^r$ as the allowable PICS for each match in round $r$. The KN procedure is then invoked to determine the winner of each match and only uses newly generated samples. Under Assumption~\ref{assumption1:IZ}, the probability of eliminating alternative $k$ in round $r$ is therefore at most $\alpha_r$. Since $\sum_{r=1}^{\infty}\alpha_r=\alpha$, the probability that alternative $k$ is eliminated during the entire selection process is at most $\alpha$, and thus the FPKT procedure delivers the prescribed PCS guarantee.

\begin{figure}[htbp]
    \centering
    \resizebox{0.8\linewidth}{!}{
    \begin{tikzpicture}[
  x=0.01cm, y=-0.01cm,
  text=bracketInk,
  font=\fontsize{8}{10}\selectfont,
  every node/.style={inner sep=0pt,outer sep=0pt},
  entry/.style={draw=bracketInk,line width=0.5pt,fill=white,
                minimum height=0.5cm,minimum width=0.8cm},
  winner/.style={entry,minimum width=1.9cm},
  source/.style={draw=bracketBlue,fill=bracketPale},
  edge/.style={draw=bracketGray,line width=0.65pt},
  heading/.style={anchor=base west,font=\fontsize{9}{11}\selectfont\bfseries},
  label/.style={anchor=base},
  card/.style={draw=bracketBorder,fill=bracketCard,
               line width=0.5pt,rounded corners=1.7pt}
]
%\path[use as bounding box] (0,0) rectangle (1440,630);

% (a) The fixed bracket. Internal nodes contain symbolic winners.
\node[label] at (120,108) {Alternatives};
\node[label] at (430,108) {Round 1};
\node[label] at (815,108) {Round 2};
\node[label] at (1220,108) {Round 3};

% Bracket connections are drawn first, behind all nodes.
\foreach \top/\bottom/\middle in {
  160/216/188,272/328/300,384/440/412,496/552/524}{
  \draw[edge] (160,\top) -- (245,\top)
             -- (245,\bottom) -- (160,\bottom);
  \draw[edge] (245,\middle) -- (335,\middle);
}
\foreach \top/\bottom/\middle in {188/300/244,412/524/468}{
  \draw[edge] (525,\top) -- (610,\top)
             -- (610,\bottom) -- (525,\bottom);
  \draw[edge] (610,\middle) -- (700,\middle);
}
\draw[edge] (930,244) -- (1010,244) -- (1010,468) -- (930,468);
\draw[edge] (1010,356) -- (1090,356);

% Initial alternatives.
\foreach \alternative/\yy in {1/160,2/216,3/272,4/328,5/384,6/440}
  \node[entry] at (120,\yy) {$\alternative$};
\node[entry,source] at (120,496) {$7$};
\node[entry,draw=bracketBlue,fill=bracketBlue,text=white]
  at (120,552) {$8$};

% Winners after round 1.
\node[winner] at (430,188) {$W_{\{1,2\}}$};
\node[winner] at (430,300) {$W_{\{3,4\}}$};
\node[winner,source] at (430,412) {$W_{\{5,6\}}$};
\node[winner] at (430,524) {$W_{\{7,8\}}$};

% Winners after rounds 2 and 3.
\node[winner,minimum width=2.3cm,source]
  at (815,244) {$W_{\{1,2,3,4\}}$};
\node[winner,minimum width=2.3cm]
  at (815,468) {$W_{\{5,6,7,8\}}$};
\node[winner,minimum width=2.6cm]
  at (1220,356) {$W_{\{1,\ldots,8\}}$};
\node[label,text=bracketGray,font=\fontsize{7}{9}\selectfont]
  at (1220,410) {Selected alternative};

% Legend and notation.
\draw[source,line width=0.5pt] (80,608) rectangle (104,632);
\node[anchor=base west,font=\fontsize{7.5}{9}\selectfont]
  at (118,628) {Opponents of alternative 8, $W_S$ denotes the winner of the alternatives in $S$.};
\end{tikzpicture}
    }
    \caption{Fixing the tournament bracket for the selection of 8 alternatives.}
    \label{fig:bracket}
\end{figure}
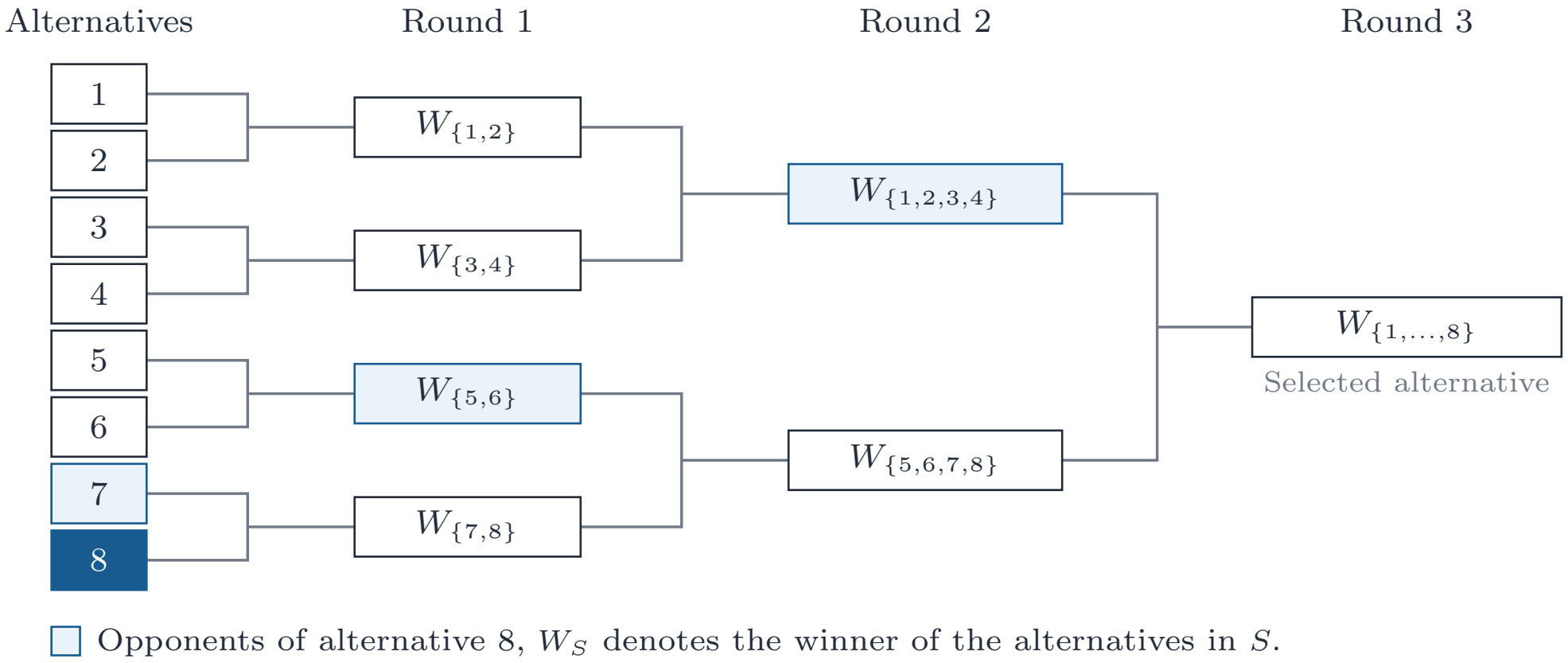

The SR-FPKT procedure follows the same round-wise selection structure as the FPKT procedure but differs in the following three respects.  First, the FPKT procedure randomly pairs the surviving alternatives in each round, whereas the SR-FPKT procedure pairs them according to a fixed tournament bracket. The bracket is determined at the beginning of the selection process and specifies how the alternatives are paired in each round.  For example, Figure~\ref{fig:bracket} illustrates the selection process of 8 alternatives. Before the selection begins, the alternatives are assigned labels \(1,\ldots,8\), and these labels remain unchanged throughout the selection process. Each line in the figure connects two alternatives that are paired in a round. We take alternative \(8\) as an example. In the first round, alternative $8$ faces its only potential opponent, alternative $7$. If it advances to the second round, it faces the winner of the match between its two potential opponents, alternatives $5$ and $6$. If it advances to the third round, it faces the winner of alternatives $1$, $2$, $3$, and $4$. Second, the FPKT procedure uses $\alpha_r$ as the allowable PICS for each match in round $r$, whereas the SR-FPKT procedure adjusts the allowable PICS to account for the number of potential opponents in that round. Specifically, with the fixed bracket, an alternative has at most $2^{r-1}$ potential opponents in round $r$. Accordingly, the SR-FPKT procedure sets the allowable PICS for each match in that round to $\beta_r=\alpha_r/2^{r-1}=\alpha/2^{2r-1}$. Third, the FPKT procedure conducts each match by invoking the KN procedure and only uses newly generated samples. In contrast, when invoking the KN procedure to conduct a match, the SR-FPKT procedure first uses, for each alternative, its historical samples in the order in which they were generated. Only after the historical samples are exhausted, the KN procedure generates new samples for the alternative, which are then appended to the historical samples and kept for use in subsequent rounds. 

Before describing the SR-FPKT procedure in detail, we first present the KN procedure that it invokes to conduct matches. When the KN procedure is used to conduct a match in round \(r\), we let \(\operatorname{KN}(\mathcal{A},\mathcal{H}^{\mathcal{A}},\beta_r,\delta,n_0)\) denote the output of the KN procedure, which is the index of the selected alternative. Here, \(\mathcal{A}\) is the set of alternatives being compared, \(\mathcal{H}^{\mathcal{A}}=\{\mathcal{H}_i:i\in\mathcal{A}\}\) records the historical samples of the alternatives in \(\mathcal{A}\), \(\beta_r\) is the allowable PICS assigned to this match, \(\delta\) is the IZ parameter defined in Assumption~\ref{assumption1:IZ}, and \(n_0\) is the first-stage sample size. In what follows, we present the implementation details of \(\operatorname{KN}(\mathcal{A},\mathcal{H}^{\mathcal{A}},\beta_r,\delta,n_0)\).

%写全文的时候改一下KN的描述就可以了，写如果用KN算法compare 两个方案的结果。
\vspace{1em}
\noindent{\bf KN $(\mathcal A,\mathcal H^{\mathcal A},\beta_r,\delta,n_0)$}
	\begin{algorithmic}\itshape
		\State \textbf{Step 1.} Let $h_r^2=(n_0-1)\big[(2\beta_r/(|\mathcal A|-1))^{-2/(n_0-1)}-1\big]$. For each alternative $i\in\mathcal A$, if the number of its historical samples is less than $n_0$, i.e., $|\mathcal{H}_i|<n_0$, generate new samples for $i$ until it has $n_0$ historical samples in total. Here, $|\cdot|$ denotes the cardinality of a set. For all $i \neq j$, compute $$S_{ij}^2=\frac{1}{n_0-1}\sum_{\ell=1}^{n_0}\left[X_{i,\ell}-X_{j,\ell}-\left(\bar X_i(n_0) - \bar X_j(n_0)\right)\right]^2 \text{ and } N_{ij} = \frac{h_r^2S_{ij}^2}{\delta^2}.$$ 
        Let $N_i=\max_{j \neq i} N_{ij}$ and $N_{\max}=\max_{i\in \mathcal A} N_i$. If $n_0 > \lceil N_{\max} \rceil$, then stop and select the alternative with the largest sample mean as the best. Otherwise, set $t=n_0$ and go to \textbf{Step 2}.
        
		\State \textbf{Step 2.} For each $i\in \mathcal A$, update $\bar X_i(t)$ based on the first $t$ samples in $\mathcal H_i$. Set $\mathcal A^{old} = \mathcal A$.  Let $$\mathcal A = \left\{i:i\in \mathcal A^{old} \text{ and } t\left[\bar X_i(t)-\bar X_j(t) \right] \ge -\max \left\{ \frac{h_r^2S_{ij}^2}{2\delta}-\frac{\delta t}{2},0 \right\}, \forall j\in \mathcal A^{old}, j \neq i \right\}.$$
        \State \textbf{Step 3.} 
        \begin{itemize}
			\item If $\left|\mathcal A\right| = 1$, stop and select the alternative whose index is in $\mathcal A$ as the best.
			\item Else if $t > \lfloor N_{\max} \rfloor$, stop and select the alternative with the largest sample mean in set $\mathcal A$ as the best.
			\item Otherwise, for each alternative $i\in\mathcal A$, if $|\mathcal H_i| = t$, generate a new sample $X_{i,t+1}$ from alternative $i$ and update $\mathcal H_i=\mathcal H_i \bigcup \{X_{i,t+1}\}$. Set $t=t+1$ and go to \textbf{Step 2}.
		\end{itemize}
	\end{algorithmic}
With the KN procedure specified above, we are now ready to present the pseudocode of the SR-FPKT procedure.

\vspace{1em}
\noindent{\bf The SR-FPKT Procedure}
	\begin{algorithmic}\itshape
		\State \textbf{Step 1.(Initialization):} Set the allowable PICS $\alpha$, the IZ parameter $\delta >0$, and the first-stage sample size $n_0$. Specify the tournament bracket, denoted by $\mathcal B$. Let $\mathcal I_r$ be the set of surviving alternatives at the beginning of round $r$ and $\mathcal H^{I_r}$ records the historical samples of the alternatives in $\mathcal I_r$. Set $r=1$ and $\mathcal I_r = \{1,2,\dots,k\}$. Initialize $\mathcal H^{I_r}=\{\mathcal H_i = \varnothing: i \in \mathcal I_r \}$.
		\State \textbf{Step 2.(Pairing):} Set $\mathcal I_{r+1}=\varnothing$ and $\mathcal H^{\mathcal I_{r+1}}=\varnothing$. Pair the alternatives in $\mathcal I_r$ according to $\mathcal B$. If there is an unpaired alternative $i$, advance it directly to the next round, that is, update $\mathcal I_{r+1}= \mathcal I_{r+1}\cup\{i\}$ and $\mathcal H^{\mathcal I_{r+1}}= \mathcal H^{\mathcal I_{r+1}}\cup\{\mathcal H_i\}$.
        \State \textbf{Step 3.(Screening):} 
        For each pair of alternatives, namely, $i$ and $j$, set $\beta_r=\alpha/2^{2r-1}$, $\mathcal A=\{i,j\}$ and $\mathcal H^{\mathcal A}=\{\mathcal H_i, \mathcal H_j\}$. Then compute $$w=\operatorname{KN} (\mathcal A,\mathcal H^{\mathcal  A},\beta_r,\delta,n_0),$$ and update $\mathcal H_w$ if alternative $w$ generates new samples in this match. Set $\mathcal I_{r+1}=\mathcal I_{r+1} \cup \{w\}$ and $\mathcal H^{\mathcal I_{r+1}}=\mathcal H^{\mathcal I_{r+1}}\cup\{\mathcal H_w\}$.
        \State \textbf{Step 4.(Stopping Rule):}
         If $|\mathcal I_r|=1$, stop and select the alternative whose index is in $\mathcal I_r$ as the best. Otherwise, set $r=r+1$ and return to \textbf{Step 2}.
	\end{algorithmic}

We make two remarks on the SR-FPKT procedure. First, to reuse samples, the SR-FPKT procedure needs to record the historical samples for all alternatives. One may argue that this recording requirement can impose a heavy memory burden. In fact, this concern can be largely addressed with a minor modification of the procedure. Notably, during the selection process, the SR-FPKT procedure does not need to keep all surviving alternatives in the same round. This flexibility can substantially reduce the number of alternatives whose historical samples must be recorded at any given time. Consider Figure~\ref{fig:bracket} again. To conduct the selection, we may first compare alternatives 1 and 2, discard the historical samples of the loser, then compare alternatives 3 and 4, and subsequently compare the winners of these two matches. Once the best among alternatives 1--4 is determined, only its historical samples need to be retained. Alternatives 5--8 are not compared until this point, after which they are compared in the same manner and their winner is compared with the winner of alternatives 1--4. Throughout this process, the procedure records the historical samples of at most 4 alternatives at any time. More generally, with this modification, the procedure records the historical samples of at most $\lceil \log_2 k\rceil+1$ alternatives simultaneously, a memory overhead that we consider acceptable. Second, when allocating the allowable PICS in each round, the SR-FPKT procedure considers all potential opponents of the best alternative, but in that round it is compared with only one of them.

\subsection{Theoretical Analysis}
In this subsection, we first show that the SR-FPKT procedure is statistically valid, and then examine its efficiency by characterizing how its expected total sample size grows with \(k\).

To prove that the SR-FPKT procedure is statistically valid, we need the following lemma which is the theoretical foundation for the KN procedure that satisfies the PCS guarantee.
\begin{lemma}[\citet{kim2001fully}]\label{lemma1:KN PCS guarantee}
    
Fix the set \(\mathcal{A}\) prior to generating any samples from its alternatives. If alternative \(i^*\) is the best alternative in \(\mathcal{A}\) and \(\mu_{i^*}-\max_{i\in\mathcal{A}\setminus\{i^*\}}\mu_i\ge\delta\), then
$$\Pr\left\{\operatorname{KN}(\mathcal{A},\mathcal{H}^{\mathcal{A}},\beta_r,\delta,n_0)\neq i^*\right\}\le\beta_r=\frac{\alpha}{2^{2r-1}}.$$

\end{lemma}
Given the fixed bracket, let \(\mathcal{O}_{i,r}\) denote the set of potential opponents of alternative \(i\) in round \(r\). Let $R=\left\lceil\log_2k\right\rceil$. With the results in Lemma \ref{lemma1:KN PCS guarantee}, we prove the following theorem.
\begin{theorem}\label{thm:1}
    If Assumption~\ref{assumption1:IZ} holds, with a probability of at least $1-\alpha$, the SR-FPKT procedure can select alternative $k$ as the best.
\end{theorem}
\begin{proof}{Proof.}
Similar to the FPKT procedure, the SR-FPKT procedure can select the best alternative in $R$ rounds. For the probability of selecting alternative \(k\), we have
\begin{eqnarray}\label{eqn:thm1-1}
    \Pr\left\{ \text{select alternative } k\right\} &&=\Pr\left\{ \bigcap_{r=1}^{R} \{\text{alternative } k \text{ wins in round } r\}\right\}\nonumber\\
    &&\ge 1-\sum_{r=1}^{R}\Pr\left\{\text{alternative } k \text{ is eliminated in round } r\right\}\nonumber\\
    &&\ge 1-\sum_{r=1}^{R} \sum_{i \in \mathcal O_{k,r}}\Pr\left\{\text{alternative } i \text{ eliminates alternative } k\text{ in round } r\right\}\nonumber\\
    &&=1-\sum_{r=1}^{R}\sum_{i \in \mathcal O_{k,r}} \Pr\left\{\operatorname{KN} (\mathcal A=\{k,i \},\mathcal H^{\mathcal  A},\beta_r,\delta,n_0) \neq k\right\} \nonumber\\
    &&\ge 1-\sum_{r=1}^{R} \sum_{i \in \mathcal O_{k,r}}\frac{\alpha}{2^{2r-1}},
\end{eqnarray}
where the last inequality holds directly from Lemma \ref{lemma1:KN PCS guarantee}. Since $|\mathcal{O}_{k,r}|\le 2^{r-1}$, we can rewrite Equation (\ref{eqn:thm1-1}) as follows
\begin{eqnarray}\label{eqn:thm1-2}
    1-\sum_{r=1}^{R} \sum_{i \in \mathcal O_{k,r}}\frac{\alpha}{2^{2r-1}}&&=1-\sum_{r=1}^{R}\left|\mathcal{O}_{k,r}\right|\times \frac{\alpha}{2^{2r-1}}\ge 1-\sum_{r=1}^{R}\frac{\alpha}{2^r}\ge 1-\alpha.
\end{eqnarray}
Combining the results listed in Equations (\ref{eqn:thm1-1}) and (\ref{eqn:thm1-2}), we have $\Pr\left\{ \text{select alternative } k\right\} \ge 1-\alpha$. This concludes the proof.\Halmos

\end{proof}

%Before examining the efficiency of the SR-FPKT procedure, we introduce two notations. Since the variances of the alternatives are uniformly bounded, the variance of the difference between any two alternatives is also bounded. Let \(\bar\sigma_{\mathrm{diff}}^2\) denote this upper bound, and let $\mathbf{N}$ denote the total sample size of the SR-FPKT procedure. We then show in the following theorem that the expected total sample size of the SR-FPKT procedure grows linearly in $k$.

Before examining the efficiency of the SR-FPKT procedure, we first introduce the following lemma, which bounds the expected maximum of possibly dependent chi-squared random variables.
\begin{lemma}\label{lemma2:maximum-chi-square}
Let \(Y_1,\ldots,Y_M\) be $M$ possibly dependent chi-squared random variables
with \(\nu>0\) degrees of freedom. Then, we have
\[
\mathbb{E}\Bigl[\max_{1\le i\le M}Y_i\Bigr]\le2\nu\ln2+4\ln M.
\]
\end{lemma}
\begin{proof}{Proof.}
   For $a > 0$, $\exp(a x)$ is strictly increasing and convex in $x \in \mathbb{R}$. Then, we have
    \begin{equation}\label{eqn:lem1-1}
		\exp\left( \frac{1}{4} \, \mathbb{E}\left[\max_{1 \le i \le M} Y_i\right] \right) 
		\le \mathbb{E}\left[ \exp\left( \frac{1}{4} \max_{1 \le i \le M} Y_i \right) \right]=\mathbb{E}\left[ \max_{1 \le i \le M} \exp\left(\frac{1}{4} Y_i\right) \right].
    \end{equation}
   The inequality follows from Jensen's inequality. For the right hand side in Equation (\ref{eqn:lem1-1}), we have
	\begin{equation}\label{eqn:lem1-2} 
		\mathbb{E}\left[ \max_{1 \le i \le M} \exp\left(\frac{1}{4} Y_i\right) \right] 
		\le \sum_{i=1}^M \mathbb{E}\left[\exp\left(\frac{1}{4}Y_i\right)\right]=\sum_{i=1}^M \left(1 - 2 \cdot \frac{1}{4}\right)^{-\frac{\nu}{2}}= M \cdot 2^{\frac{\nu}{2}},
	\end{equation}
	where the first equality follows from the definition of the moment generating function of a chi-squared random variable with $\nu$ degrees of freedom. Combining the results listed in Equations (\ref{eqn:lem1-1}) and (\ref{eqn:lem1-2}), we have
    \begin{equation*}
        \exp\left( \frac{1}{4} \, \mathbb{E}\left[\max_{1 \le i \le M} Y_i\right] \right) \le  M \cdot 2^{\nu/2}\Rightarrow \mathbb{E}\left[\max_{1 \le i \le M} Y_i\right] \le 2\nu\ln 2+ 4\ln M.
    \end{equation*}
    This concludes the proof.\Halmos
\end{proof}

For each \(r\ge1\), under the fixed bracket, we can partition \(\mathcal{K}\) into \(\lceil k/2^r\rceil\) subsets, denoted by \(\mathcal{P}_{r,\ell}\), for \(\ell=1,2,\ldots,\lceil k/2^r\rceil\). This partition has the following properties. (i) Each subset contains at most \(2^r\) alternatives. When \(k\) is not a multiple of \(2^r\), some subsets may be empty. (ii) Any two alternatives that may compete against each other in the first \(r\) rounds belong to the same subset, whereas alternatives in different subsets cannot compete against each other in these rounds. (iii) Exactly one alternative in each subset \(\mathcal{P}_{r,\ell}\) survives after round \(r\), and all the others are eliminated. For example, in Figure~\ref{fig:bracket}, the eight alternatives are partitioned into \(\{1,2\}\), \(\{3,4\}\), \(\{5,6\}\), and \(\{7,8\}\) for $r=1$ and \(\{1,2,3,4\}\) and \(\{5,6,7,8\}\) for $r=2$. Let \(\mathbf{N}_i\) denote the total sample size of alternative \(i\), \(\mathrm{E}_{i,r}\) the event that alternative \(i\) is eliminated in round \(r\), \(\mathrm{W}_i\) the event that alternative \(i\) is selected by the SR-FPKT procedure, and \(\mathbb{I}\{\cdot\}\) the indicator function. Then, with the results listed in Lemma \ref{lemma2:maximum-chi-square}, we prove the following lemmas.
\begin{lemma}\label{lemma3}
For \(r\ge1\) and \(\ell=1,\ldots,\lceil k/2^r\rceil\),
\[
\sum_{i\in\mathcal{P}_{r,\ell}}\mathbb{E}\left[\mathbf{N}_i\mathbb{I}\{\mathrm{E}_{i,r}\}\right]\le n_0+\frac{h_r^2\sigma_{upper}^2}{\delta^2}\left(2\ln 2+\frac{4\left(2r-1\right)\ln 2}{n_0-1}\right).
\]
\end{lemma}
\begin{proof}{Proof}
    If alternative $i$ is eliminated in round $r$, it participates $r$ matches in total. Since the SR-FPKT procedure reuses historical samples, the total sample size of alternative \(i\) does not accumulate across its \(r\) matches; instead, it equals the maximum number of samples that any of these matches requires. Notice that \(h_r^2\) is increasing in \(r\). By the stopping rule of the KN procedure, in any of the first \(r\) rounds and for whichever match alternative \(i\) participates in, the number of samples that alternative \(i\) uses in that match is at most $n_0+\max_{j\in\mathcal{P}_{r,\ell}}h_r^2S_{ij}^2/\delta^2$. Then, we have
\begin{eqnarray}\label{eqn:lemma3-1}
    \mathbb{E}\left[\mathbf{N}_i\mathbb{I}\{\mathrm{E}_{i,r}\}\right]&&\le \mathbb{E}\left[\left(n_0+\max_{j\in\mathcal{P}_{r,\ell},i\ne j}\frac{h_r^2S_{ij}^2}{\delta^2}\right)\mathbb{I}\{\mathrm{E}_{i,r}\}\right]\nonumber\\
    &&\le \mathbb{E}\left[\left(n_0+\max_{i', j\in\mathcal{P}_{r,\ell},i'\ne j}\frac{h_r^2S_{i'j}^2}{\delta^2}\right)\mathbb{I}\{\mathrm{E}_{i,r}\}\right]\nonumber\\
    &&\le \mathbb{E}\left[\left(n_0+\frac{h_r^2}{\delta^2}\max_{i',j\in\mathcal{P}_{r,\ell},i'\ne j}\frac{\sigma_{upper}^2}{n_0-1}\frac{\left(n_0-1\right)S_{i'j}^2}{\sigma_{i'j}^2}\right)\mathbb{I}\{\mathrm{E}_{i,r}\}\right]\nonumber\\
    &&= \mathbb{E}\left[\left(n_0+\frac{h_r^2\sigma_{upper}^2}{\delta^2\left(n_0-1\right)}\max_{i',j\in\mathcal{P}_{r,\ell},i'\ne j}\frac{\left(n_0-1\right)S_{i'j}^2}{\sigma_{i'j}^2}\right)\mathbb{I}\{\mathrm{E}_{i,r}\}\right].
\end{eqnarray}
With Equation (\ref{eqn:lemma3-1}), we can deduce that
\begin{eqnarray}\label{eqn:lemma3-2}
    \sum_{i\in\mathcal{P}_{r,\ell}}\mathbb{E}\left[\mathbf{N}_i\mathbb{I}\{\mathrm{E}_{i,r}\}\right]&&\le \sum_{i\in\mathcal{P}_{r,\ell}}\mathbb{E}\left[\left(n_0+\frac{h_r^2\sigma_{upper}^2}{\delta^2\left(n_0-1\right)}\max_{i',j\in\mathcal{P}_{r,\ell},i'\ne j}\frac{\left(n_0-1\right)S_{i'j}^2}{\sigma_{i'j}^2}\right)\mathbb{I}\{\mathrm{E}_{i,r}\}\right]\nonumber\\
    &&= \mathbb{E}\left[\left(n_0+\frac{h_r^2\sigma_{upper}^2}{\delta^2\left(n_0-1\right)}\max_{i',j\in\mathcal{P}_{r,\ell},i'\ne j}\frac{\left(n_0-1\right)S_{i'j}^2}{\sigma_{i'j}^2}\right)\sum_{i\in\mathcal{P}_{r,\ell}}\mathbb{I}\{\mathrm{E}_{i,r}\}\right]\nonumber\\
    &&\le\mathbb{E}\left[n_0+\frac{h_r^2\sigma_{upper}^2}{\delta^2\left(n_0-1\right)}\max_{i',j\in\mathcal{P}_{r,\ell},i'\ne j}\frac{\left(n_0-1\right)S_{i'j}^2}{\sigma_{i'j}^2}\right],
\end{eqnarray}
where the last inequality holds because at most two alternatives in \(\mathcal{P}_{r,\ell}\) survive to round \(r\) and are compared with each other. Thus, at most one alternative in \(\mathcal{P}_{r,\ell}\) is eliminated in round $r$, i.e., \(\sum_{i\in\mathcal{P}_{r,\ell}}\mathbb{I}\{\mathrm{E}_{i,r}\}\le 1\). Since \((n_0-1)S_{i'j}^2/\sigma_{i'j}^2\) follows a chi-squared distribution with \(n_0-1\) degrees of freedom, by Lemma~\ref{lemma2:maximum-chi-square}, we can rewrite Equation~\eqref{eqn:lemma3-2} as follows
\begin{eqnarray}\label{eqn:lemma3-3}
    \mathbb{E}\left[n_0+\frac{h_r^2\sigma_{upper}^2}{\delta^2\left(n_0-1\right)}\max_{i',j\in\mathcal{P}_{r,\ell},i'\ne j}\frac{\left(n_0-1\right)S_{i'j}^2}{\sigma_{i'j}^2}\right]&&=n_0+\frac{h_r^2\sigma_{upper}^2}{\delta^2\left(n_0-1\right)}\mathbb{E}\left[\max_{i',j\in\mathcal{P}_{r,\ell},i'\ne j}\frac{\left(n_0-1\right)S_{i'j}^2}{\sigma_{i'j}^2}\right]\nonumber\\
    &&\le n_0+\frac{h_r^2\sigma_{upper}^2}{\delta^2\left(n_0-1\right)}\left(2\left(n_0-1\right)\ln 2+4\ln \left(2^{2r-1}-2^{r-1}\right)\right)\nonumber\\
    &&\le n_0+\frac{h_r^2\sigma_{upper}^2}{\delta^2\left(n_0-1\right)}\left(2\left(n_0-1\right)\ln 2+4\ln 2^{2r-1}\right)\nonumber\\
    &&=n_0+\frac{h_r^2\sigma_{upper}^2}{\delta^2}\left(2\ln 2+\frac{4\left(2r-1\right)\ln 2}{n_0-1}\right),
\end{eqnarray}
where the first inequality follows from Lemma~\ref{lemma2:maximum-chi-square}. Futhermore, since \(\mathcal{P}_{r,\ell}\) contains at most \(2^r\) alternatives and \(S_{i'j}^2=S_{ji'}^2\), the maximum is taken over at most \(2^{2r-1}-2^{r-1}\) distinct elements. Combining the results listed in Equations (\ref{eqn:lemma3-2}) and (\ref{eqn:lemma3-3}), we have
\begin{equation*}
    \sum_{i\in\mathcal{P}_{r,\ell}}\mathbb{E}\left[\mathbf{N}_i\mathbb{I}\{\mathrm{E}_{i,r}\}\right]\le n_0+\frac{h_r^2\sigma_{upper}^2}{\delta^2}\left(2\ln 2+\frac{4\left(2r-1\right)\ln 2}{n_0-1}\right).
\end{equation*}
This concludes the proof. \Halmos
\end{proof}

\begin{lemma}\label{lemma4}
For $\sum_{i\in\mathcal{K}}\mathbb{E}\left[\mathbf{N}_i\mathbb{I}\{\mathrm{W}_i\}\right]$, we have
\[
\sum_{i\in\mathcal{K}}\mathbb{E}\left[\mathbf{N}_i\mathbb{I}\{\mathrm{W}_i\}\right]\le n_0+\frac{h_{R}^2\sigma_{upper}^2}{\delta^2}\left(2\ln 2+\frac{4\left(2\left\lceil\log_2 k\right\rceil-1\right)\ln 2}{n_0-1}\right).
\]
\end{lemma}
\begin{proof}{Proof}
The proof is similar to that of Lemma~\ref{lemma3}. If alternative \(i\) is selected by the procedure, then over the entire selection process, each of the other \(k-1\) alternatives may be a potential opponent of \(i\). Then, for $\mathbb{E}\left[\mathbf{N}_i\mathbb{I}\{\mathrm{W}_i\}\right]$, we have
\begin{eqnarray}\label{eqn:lemma4-1}
    \mathbb{E}\left[\mathbf{N}_i\mathbb{I}\{\mathrm{W}_i\}\right]&&\le \mathbb{E}\left[\left(n_0+\max_{j\in\mathcal{K},i\ne j}\frac{h_{R}^2S_{ij}^2}{\delta^2}\right)\mathbb{I}\{\mathrm{W}_i\}\right]\nonumber\\
    &&\le \mathbb{E}\left[\left(n_0+\max_{i',j\in\mathcal{K},i'\ne j}\frac{h_{R}^2S_{i'j}^2}{\delta^2}\right)\mathbb{I}\{\mathrm{W}_i\}\right]\nonumber\\
     &&\le \mathbb{E}\left[\left(n_0+\frac{h_{R}^2\sigma_{upper}^2}{\delta^2\left(n_0-1\right)}\max_{i',j\in\mathcal{K},i'\ne j}\frac{\left(n_0-1\right)S_{i'j}^2}{\sigma_{i'j}^2}\right)\mathbb{I}\{\mathrm{W}_i\}\right].
\end{eqnarray}
With Equation (\ref{eqn:lemma4-1}), we have
\begin{eqnarray}\label{eqn:lemma4-2}
    \sum_{i\in\mathcal{K}}\mathbb{E}\left[\mathbf{N}_i\mathbb{I}\{\mathrm{W}_i\}\right]&&\le \sum_{i\in\mathcal{K}}\mathbb{E}\left[\left(n_0+\frac{h_{R}^2\sigma_{upper}^2}{\delta^2\left(n_0-1\right)}\max_{i',j\in\mathcal{K},i'\ne j}\frac{\left(n_0-1\right)S_{i'j}^2}{\sigma_{i'j}^2}\right)\mathbb{I}\{\mathrm{W}_i\}\right]\nonumber\\
    &&=\mathbb{E}\left[\left(n_0+\frac{h_{R}^2\sigma_{upper}^2}{\delta^2\left(n_0-1\right)}\max_{i',j\in\mathcal{K},i'\ne j}\frac{\left(n_0-1\right)S_{i'j}^2}{\sigma_{i'j}^2}\right)\sum_{i\in\mathcal{K}}\mathbb{I}\{\mathrm{W}_i\}\right]\nonumber\\
    &&=\mathbb{E}\left[n_0+\frac{h_{R}^2\sigma_{upper}^2}{\delta^2\left(n_0-1\right)}\max_{i',j\in\mathcal{K},i'\ne j}\frac{\left(n_0-1\right)S_{i'j}^2}{\sigma_{i'j}^2}\right]\nonumber\\
    &&=n_0+\frac{h_{R}^2\sigma_{upper}^2}{\delta^2\left(n_0-1\right)}\mathbb{E}\left[\max_{i',j\in\mathcal{K},i'\ne j}\frac{\left(n_0-1\right)S_{i'j}^2}{\sigma_{i'j}^2}\right]\nonumber\\
    &&\le n_0+\frac{h_R^2\sigma_{upper}^2}{\delta^2\left(n_0-1\right)}\left(2\left(n_0-1\right)\ln 2+4\ln \left(\frac{k\left(k-1\right)}{2}\right)\right)\nonumber\\
    &&\le n_0+\frac{h_{R}^2\sigma_{upper}^2}{\delta^2}\left(2\ln 2+\frac{4\left(2\left\lceil\log_2 k\right\rceil-1\right)\ln 2}{n_0-1}\right),\nonumber
\end{eqnarray}
where the second equality holds because only one alternative can be selected by the SR-FPKT procedure; the second inequality holds because \(\mathcal{K}\) contains \(k\) alternatives and \(S_{i'j}^2=S_{ji'}^2\), and hence the maximum is taken over at most \(k(k-1)/2\) distinct elements; and the last inequality holds because \(k\le 2^{\left\lceil\log_2 k\right\rceil}\). This concludes the proof.\Halmos
\end{proof}

Using Lemmas~\ref{lemma3} and~\ref{lemma4}, we establish the following theorem, which shows that the expected total sample size of the SR-FPKT procedure grows linearly in \(k\).
\begin{theorem}\label{thm:2}
    If $n_0\ge 8$, the SR-FPKT procedure satisfies
	\begin{equation*}
	    \mathbb{E}[\mathbf{N}]\leq\left(2n_0+\frac{16(n_0-1)\sigma_{upper}^2}{\alpha^{\frac{2}{n_0-1}}\delta^2}\right)k,
	\end{equation*}
	for all $k\geq 2$.
\end{theorem}
\begin{proof}{Proof}
Every alternative is either eliminated once, in some round, or selected as the final winner. For ease of notation, let $c_{r,n_0} = 2\ln 2+4(2r-1)\ln 2/(n_0-1)$ for $r=1,\ldots,R$. Then, we can decompose \(\mathbb{E}[\mathbf{N}]\) as follows
    \begin{eqnarray}\label{eq:thm2-1}\mathbb{E}\left[\mathbf{N}\right]&&=\sum_{r=1}^{R}\sum_{i\in\mathcal{K}}\mathbb{E}\left[\mathbf{N}_i\mathbb{I}\lbrace \mathrm{E}_{i,r}\rbrace\right]+\sum_{i\in\mathcal{K}}\mathbb{E}\left[\mathbf{N}_i\mathbb{I}\{\mathrm{W}_i\}\right]\nonumber\\
    &&= \sum_{r=1}^{R}\sum_{\ell=1}^{\left\lceil{k}/{2^r}\right\rceil}\sum_{i\in\mathcal{P}_{r,\ell}}\mathbb{E}\left[\mathbf{N}_i\mathbb{I}\lbrace \mathrm{E}_{i,r}\rbrace\right]+\sum_{i\in\mathcal{K}}\mathbb{E}\left[\mathbf{N}_i\mathbb{I}\{\mathrm{W}_i\}\right]\nonumber\\
    &&\leq
    \sum_{r=1}^{R}\left\lceil\frac{k}{2^r}\right\rceil \left( n_0 + \frac{h_r^2\sigma_{upper}^2}{\delta^2}c_{r,n_0}
	\right)+n_0+\frac{h_R^2\sigma_{upper}^2}{\delta^2}c_{R,n_0}
	\nonumber\\
	&&\leq n_0\left(1+\sum_{r=1}^{R}\left(\frac{k}{2^r}+1\right)\right)+\frac{\sigma_{upper}^2}{\delta^2}\left(\sum_{r=1}^{R}\left(\frac{k}{2^r}+1\right) h_r^2 c_{r,n_0} +h_R^2 c_{R,n_0}\right)\nonumber\\
	&&\leq 2kn_0+\frac{\sigma_{upper}^2}{\delta^2}\left(
	\sum_{r=1}^{R}\left(\frac{k}{2^r}+1\right) h_r^2 c_{r,n_0}+h_R^2 c_{R,n_0}\right),
    \end{eqnarray}
	where the first inequality follows from Lemma~\ref{lemma3} and \ref{lemma4}. The second inequality follows from the fact that $\lceil k/2^r\rceil \le k/2^r + 1$. The last inequality holds because $\sum_{r=1}^{R}k/2^r  \le k$ and $1+R \le k$ when $k\geq 2$. By the definition of $h_r^2$ and the condition that $n_0\geq 8$, we have
	\begin{eqnarray}\label{eq:thm2-2}
		h_r^2 c_{r,n_0}
        &&=(n_0-1)\left(
		\frac{2^{\frac{4(r-1)}{n_0-1}}}{\alpha^{\frac{2}{n_0-1}}}-1
		\right)
		\left(2\ln 2+
		\frac{4(2r-1)\ln 2}{n_0-1}\right)
        \nonumber\\
        &&\leq (n_0-1)\ln 2\left(
		\frac{2^{\frac{4(r-1)}{n_0-1}}}{\alpha^{\frac{2}{n_0-1}}}
		\right)
		\left(2+
		\frac{8r-4}{n_0-1}\right)
        \nonumber\\
        &&\leq
		\frac{(n_0-1)\ln 2}
		{7\alpha^{\frac{2}{n_0-1}}}
		\left(\frac{3}{2}\right)^{r-1}(8r+10),
	\end{eqnarray}
	where the last inequality holds because $n_0-1\geq 7$ and $2^{4/(n_0-1)}\leq 2^{4/7}<3/2$. Let $\gamma_r = (3/2)^{r-1}(8r+10)$ for $r=1,\ldots,R$. Plugging the result in  Equation (\ref{eq:thm2-1}) into (\ref{eq:thm2-2}), we have
	\begin{eqnarray}\label{eq:thm2-3}
		\mathbb{E}\left[\mathbf{N}\right]
		&&\leq 2kn_0+
		\frac{(n_0-1)\sigma_{upper}^2\ln 2}
		{7\alpha^{\frac{2}{n_0-1}}\delta^2}\left(
		\sum_{r=1}^{R}
		\left(\frac{k}{2^r}+1\right)
		\gamma_r+\gamma_R\right)
		\nonumber\\
		&&\leq 2kn_0+
		\frac{(n_0-1)\sigma_{upper}^2\ln 2}
		{7\alpha^{\frac{2}{n_0-1}}\delta^2}\left(
		k\sum_{r=1}^{\infty}
		\frac{\gamma_r}{2^r}
		+\sum_{r=1}^{R}\gamma_r
		+\gamma_R
		\right)
		\nonumber\\
		&&=2kn_0+
		\frac{(n_0-1)\sigma_{upper}^2\ln 2}
		{7\alpha^{\frac{2}{n_0-1}}\delta^2}
		\left(
		84k+12+\frac{16}{3}(4R-1)
		\left(\frac{3}{2}\right)^R
		\right)
		\nonumber\\
		&&\leq 2kn_0+
		\frac{144(n_0-1)\sigma_{upper}^2 k\ln 2}
		{7\alpha^{\frac{2}{n_0-1}}\delta^2}
		\nonumber\\
		&&\leq
		\left(
		2n_0+\frac{16(n_0-1)\sigma_{upper}^2}
		{\alpha^{\frac{2}{n_0-1}}\delta^2}
		\right)k,
	\end{eqnarray}
where the equality follows from the facts that $\sum_{r=1}^{\infty}\gamma_r/2^r=84$ and $\sum_{r=1}^{R}\gamma_r=12+(16R-12)(3/2)^R$. Moreover, the third inequality holds because $(4R-1)(3/4)^R\leq 5$ and $2^R<2k$ for all $R\geq 1$. The last inequality holds because $144\ln 2/7<16$.
This concludes the proof. \Halmos
\end{proof}

Theorems~\ref{thm:1} and~\ref{thm:2} establish that the SR-FPKT procedure is statistically
valid and sample-rate optimal. To quantify the improvement in the
theoretical bound, recall that Theorem~4 of \citet{zhong2022knockout}
gives the following upper bound on the expected total sample size of
the FPKT procedure:
\[
\left(4(n_0+1)+
\frac{16(n_0-1)\sigma_{upper}^2}
{\alpha^{\frac{2}{n_0-1}}\delta^2}\right)k.
\]
Comparing this bound with that in Theorem~2, we see that, for
$n_0\geq 8$, the upper bound for the SR-FPKT procedure is smaller
by $(2n_0+4)k$, while preserving the prescribed PCS guarantee and
sample-rate optimality.

\section{The SR-FBKT Procedure}
\label{sec4:SR-FBKT}
In this section, we first briefly review the FBKT procedure. We then present the SR-FBKT procedure and highlight the differences between the two procedures. Finally, we examine the efficiency of the SR-FBKT procedure.
\subsection{The Procedure}
The FBKT procedure adopts the same round-wise selection structure to that of the FPKT procedure. The two procedures differ in the way each match is conducted. The FPKT procedure invokes the fully sequential KN procedure to conduct each match, whereas the FBKT procedure conducts each match by comparing sample means. Specifically, before the selection begins, the FBKT procedure allocates the sampling budget $N_r$ to each round $r$, subject to $\sum_{r=1}^{\lceil\log_2 k\rceil}N_r\leq N$. In each round, after randomly pairing the surviving alternatives, in each match, the FBKT procedure generates an equal number of new samples for each alternative based on the allocated sampling budget $N_r$. The procedure then computes the sample mean of each alternative using only its newly generated samples in this round. The alternative with the larger sample mean advances to the next round, while the other is eliminated. 

Compared with the FBKT procedure, the SR-FBKT procedure has two distinct features. First, the FBKT procedure randomly pairs the surviving alternatives in each round, whereas the SR-FBKT procedure pairs them according to a fixed bracket. Like the SR-FPKT procedure, the SR-FBKT procedure pre-specifies the bracket before the selection begins; the bracket determines how the alternatives are paired in each round. Second, unlike the FBKT procedure, which determines the winner using only the newly generated samples in the current round, the SR-FBKT procedure compares the two alternatives in a match using all samples they have generated so far. The detailed descriptions of the SR-FBKT procedure are presented as follows.

\vspace{1em}
\noindent{\bf The SR-FBKT Procedure}
\begin{algorithmic}\itshape
	\State \textbf{Step 1.(Initialization):}
	Set the total sampling budget $N$. Determine the sampling budget $N_r\ge0$ allocated to each round $r$, with $\sum_{r=1}^{\lceil\log_2 k\rceil}N_r\le N$. Specify the tournament bracket $\mathcal B$. Let $\mathcal I_r$ be the set of surviving alternatives at the beginning of round $r$ and $\mathcal H^{I_r}$ records the historical samples of the alternatives in $\mathcal I_r$, and let $T_r$ denote the cumulative sample size of each surviving alternatives at the end of round $r$. Set $r=1$ and $\mathcal I_r = \{1,2,\dots,k\}$, initialize $\mathcal H^{I_r}=\{\mathcal H_i = \varnothing: i \in \mathcal I_r \}$ and $T_0=0$.
	
	\State \textbf{Step 2.(Pairing):}
	Initialize $\mathcal I_{r+1}=\varnothing$ and $\mathcal H^{\mathcal I_{r+1}}=\varnothing$. Set $\mathcal N_r=\lfloor N_r/|\mathcal I_r|\rfloor$ and $T_{r}=T_{r-1} + \mathcal N_r$. For each alternative $i\in\mathcal I_r$, if the number of its historical samples is less than $T_r$, generate new samples for $i$ until it has $T_r$ historical samples in total and append them to $\mathcal H_i$, then update $\bar X_i(T_r)$ based on the first $T_r$ samples in $\mathcal H_i$. Pair the alternatives in $\mathcal I_r$ according to $\mathcal B$. If there is an unpaired alternative $i$, then advance alternative $i$ directly to the next round, that is, update $\mathcal I_{r+1}=\mathcal I_{r+1}\cup\{i\}$ and $\mathcal H^{\mathcal I_{r+1}}= \mathcal H^{\mathcal I_{r+1}}\cup\{\mathcal H_i\}$.
	
	\State \textbf{Step 3.(Screening):}
	For each pair of alternatives, namely, $i$ and $j$, let $w$ denote the winner of the match. Let $w=i$ if $\bar X_i(T_r)\ge\bar X_j(T_r)$ and $w=j$ otherwise. Update $\mathcal I_{r+1}=\mathcal I_{r+1}\cup\{w\}$ and $\mathcal H^{\mathcal I_{r+1}}= \mathcal H^{\mathcal I_{r+1}}\cup\{\mathcal H_w\}$.
	
	\State \textbf{Step 4.(Stopping Rule):}
	If $|\mathcal I_{r+1}|=1$, stop and select the alternative whose
	index is in $\mathcal I_{r+1}$ as the best.
	Otherwise, set $r=r+1$ and return to \textbf{Step 2}.
\end{algorithmic}

We make two remarks on the SR-FBKT procedure. First, in the above description, we use \(\mathcal{H}_i\) to record the historical samples of alternative \(i\). In practice, to reduce memory overhead, we only need to record the cumulative sample mean of each surviving alternative from one round to the next, because conducting a match in the SR-FBKT procedure only requires comparing the sample means of two alternatives. This modification has no impact on the theoretical analysis of the procedure. Second, similar to the FBKT procedure, the SR-FBKT procedure allows the user to choose how the sampling budget is allocated across rounds.

\subsection{Theoretical Analysis}
In this subsection, we show that any allocation rule that makes the FBKT procedure sample-rate optimal also makes the SR-FBKT procedure sample-rate optimal. In particular, we consider the sample allocation rule that, for a fixed integer \(\phi\ge2\), sets $N_r=\left\lfloor r\left(\phi-1/\phi\right)^r/(\phi(\phi-1))N \right\rfloor$ for $r\geq 1$.  Since $\sum_{r=1}^{\infty}r((\phi-1)/\phi)^r=\phi(\phi-1)$ and $R=\left\lceil\log_2k\right\rceil$, we have $\sum_{r=1}^{R}N_r\leq N$.

To conduct the analysis, we first introduce the following lemma, which bounds the ratio of two standard normal tail probabilities. Let $\Phi(\cdot)$ denote the cumulative distribution function
of a standard normal random variable. 

\begin{lemma}\label{lemma5:normal-tail}
For any
$x,y\geq 0$, we have
$$
\frac{\Phi\left(-\sqrt{x^2+y}\right)}{\Phi(-x)}
\leq \exp\left(-\frac{y}{2}\right).
$$
\end{lemma}
\begin{proof}{Proof.}
Since $\sqrt{x^2+y}\geq x$, we have
\begin{eqnarray}\label{lemma5:eqn1}
    \Phi\left(-\sqrt{x^2+y}\right)
&&=\frac{1}{\sqrt{2\pi}}\int_{-\infty}^{-\sqrt{x^2+y}}
\exp\left(-\frac{z^2}{2}\right)\,dz\nonumber\\
&&=\frac{1}{\sqrt{2\pi}}\int_{\sqrt{x^2+y}}^{\infty}
\exp\left(-\frac{z^2}{2}\right)\,dz\nonumber\\
&&=\frac{1}{\sqrt{2\pi}}\int_{0}^{\infty}
\exp\left(-\frac{\left(z'+\sqrt{x^2+y}\right)^2}{2}\right)\,dz'.
\end{eqnarray}
It can be checked that $(z'+\sqrt{x^2+y})^2\ge (z'+x)^2+y$. We can rewrite Equation (\ref{lemma5:eqn1}) as follows
\begin{eqnarray}\label{lemma5:eqn2}
    \frac{1}{\sqrt{2\pi}}\int_{0}^{\infty}
\exp\left(-\frac{\left(z'+\sqrt{x^2+y}\right)^2}{2}\right)\,dz'&&\le \frac{\exp\left(-\frac{y}{2}\right)}{\sqrt{2\pi}}\int_{0}^{\infty}
\exp\left(-\frac{\left(z'+x\right)^2}{2}\right)\,dz'\nonumber\\
&&=\exp\left(-\frac{y}{2}\right)\Phi\left(-x\right).
\end{eqnarray}
Combining the results listed in Equations (\ref{lemma5:eqn1}) and (\ref{lemma5:eqn2}), we have $\Phi\left(-\sqrt{x^2+y}\right)/\Phi\left(-x\right)\le\exp\left(-y/2\right)$. This concludes the proof. \Halmos
\end{proof}

Under the allocation rule that sets \(N_r=\left\lfloor r\left(\phi-1/\phi\right)^r/(\phi(\phi-1))N \right\rfloor\), we establish the following lemma, which gives a lower bound on \(T_r\) for \(r=1,\ldots,R\).

\begin{lemma}\label{lemma6:cumulative-sample-size}
If $N/k\geq\eta$ for some constant $\eta>0$, then, for
$r=1,\ldots,R$, we have
$$
T_r\geq\left(1+\frac{r(r+1)}{2}\right)
\left\lfloor\frac{\eta}{2\phi^2}\right\rfloor.
$$
\end{lemma}
\begin{proof}{Proof}
Since $|\mathcal{I}_1|=k$, for $r=1$, we have
\begin{equation}\label{eq:lemma6-1}
    \mathcal{N}_1=\left\lfloor\frac{N_1}{\left|\mathcal{I}_1\right|}\right\rfloor=\left\lfloor\left\lfloor\frac{N}{\phi^2}\right\rfloor\times\frac{1}{k}\right\rfloor=\left\lfloor\frac{N}{k\phi^2}\right\rfloor\ge \left\lfloor\frac{\eta}{\phi^2}\right\rfloor
\ge 2\left\lfloor\frac{\eta}{2\phi^2}\right\rfloor.
\end{equation}
For $r\ge 2$, we have
\begin{eqnarray}\label{eq:lemma6-2}
\mathcal{N}_r
=\left\lfloor\frac{N_r}{|\mathcal{I}_r|}\right\rfloor
=\left\lfloor\frac{r}{\phi(\phi-1)}
\left(\frac{\phi-1}{\phi}\right)^r
\frac{N}{|\mathcal{I}_r|}\right\rfloor
\geq\left\lfloor\frac{r\eta}{2\phi^2}
\left(\frac{2(\phi-1)}{\phi}\right)^{r-1}\right\rfloor
\geq\left\lfloor\frac{r\eta}{2\phi^2}\right\rfloor
\geq r\left\lfloor\frac{\eta}{2\phi^2}\right\rfloor,
\end{eqnarray}
where the first inequality holds
because $N\geq\eta k$ and
$|\mathcal{I}_r|\le \lceil k/2^{r-1}\rceil\leq 2k/2^{r-1}$
for $r=2,\ldots,R$. The second inequality follows from
$\left(2\left(\phi-1\right)/\phi\right)\ge 1$ for $\phi\geq 2$ and $r\ge1$.
Combining the results listed in Equations~(\ref{eq:lemma6-1})
and~(\ref{eq:lemma6-2}), we have
$$
T_r=\sum_{s=1}^{r}\mathcal{N}_s
\geq\left(2+\sum_{s=2}^{r}s\right)
\left\lfloor\frac{\eta}{2\phi^2}\right\rfloor
=\left(1+\frac{r(r+1)}{2}\right)
\left\lfloor\frac{\eta}{2\phi^2}\right\rfloor.
$$
This concludes the proof.\Halmos
\end{proof}

Recall that $\mathcal{O}_{k,r}$ denotes the set of potential
opponents of alternative $k$ in round $r$ under the fixed
bracket. With the results in Lemmas~\ref{lemma5:normal-tail}
and~\ref{lemma6:cumulative-sample-size}, we establish the
following theorem.

\begin{theorem}\label{thm:3}
If Assumption~\ref{assumption1:IZ} holds and  $N_r=\left\lfloor r\left(\phi-1/\phi\right)^r/{\phi(\phi-1)}N \right\rfloor$ for $r\geq 1$, for any positive constant $\eta\geq2\phi^2\left\lceil\sigma_{upper}^2/(2\delta^2)\right\rceil$, if $N/k\geq\eta$, the PCS of the SR-FBKT procedure satisfies
$$
\mathrm{PCS}>\exp\left(-\frac{8\phi^2\sigma_{upper}^2}{\eta\delta^2}\right),
$$
for all $k\geq 2$. 
\end{theorem}

\begin{proof}{Proof}
As in the SR-FPKT procedure, alternative $k$ is selected as the best if and only if it survives all $R$ rounds. Given the fixed bracket, for the probability of selecting alternative $k$, we have
\begin{eqnarray}\label{eq:thm3-1}
\mathrm{PCS}
&&=\Pr\left\{\bigcap_{r=1}^{R}
\{\text{alternative }k\text{ survives round }r\}\right\}\nonumber\\
&&\geq 1-\sum_{r=1}^{R}\Pr\left\{\text{alternative } k \text{ is eliminated in round } r\right\}\nonumber\\
&&\geq 1-\sum_{r=1}^{R}\sum_{i\in\mathcal{O}_{k,r}}\Pr\left\{\bar X_k(T_r) < \bar X_i(T_r)\right\}\nonumber\\
&&\geq 1-\sum_{r=1}^{R}\sum_{i\in\mathcal{O}_{k,r}}\Pr\left\{\frac{\bar X_k(T_r) - \bar X_i(T_r) - \mu_k + \mu_i}{\frac{\sigma_{ki}}{\sqrt{T_r}}} < \sqrt{T_r} \frac{\mu_i-\mu_k}{\sigma_{ki}}\right\}\nonumber\\
&&= 1-\sum_{r=1}^{R}\sum_{i\in\mathcal{O}_{k,r}}\Phi\left(-\sqrt{T_r}\frac{\mu_k-\mu_i}{\sigma_{ki}}  \right).
\end{eqnarray}
Since $\mu_k-\mu_i\ge \delta$, $\sigma_{ki}\le \sigma_{upper}$, and by Lemma \ref{lemma6:cumulative-sample-size}, $T_r\ge (1+r(r+1)/2)\lfloor\eta/(2\phi^2)\rfloor$, we can rewrite Equation (\ref{eq:thm3-1}) as follows
\begin{eqnarray}\label{eq:thm3-2}
    1-\sum_{r=1}^{R}\sum_{i\in\mathcal{O}_{k,r}}\Phi\left(-\sqrt{T_r}\frac{\mu_k-\mu_i}{\sigma_{ki}}  \right)&&\ge 1-\sum_{r=1}^{R}\sum_{i\in\mathcal{O}_{k,r}}\Phi\left(-\sqrt{\frac{\delta^2}{\sigma_{upper}^2} \left\lfloor\frac{\eta}{2\phi^2}\right\rfloor \left(1+\frac{r(r+1)}{2}\right)}  \right)\nonumber\\
    &&\geq 1-\sum_{r=1}^{R} 2^{r-1} \Phi\left(-\sqrt{\frac{\delta^2}{\sigma_{upper}^2} \left\lfloor\frac{\eta}{2\phi^2}\right\rfloor \left(1+\frac{r(r+1)}{2}\right)}  \right),
\end{eqnarray}
where the last inequality holds because $|\mathcal{O}_{k,r}|\le 2^{r-1}$. For ease of notation, let $\lambda=\delta^2\lfloor\eta/(2\phi^2)\rfloor/(2\sigma_{upper}^2)$. Because $\eta\geq2\phi^2\left\lceil\sigma_{upper}^2/ (2\delta^2)\right\rceil$, we have $\lfloor\eta/(2\phi^2)\rfloor \geq\lceil\sigma_{upper}^2/(2\delta^2)\rceil$ and hence $\lambda\geq 1/4$. Then, we can rewrite Equation~(\ref{eq:thm3-2}) as follows
\begin{eqnarray}\label{eq:thm3-3}
&&1-\sum_{r=1}^{R} 2^{r-1} \Phi\left(-\sqrt{\frac{\delta^2}{\sigma_{upper}^2} \left\lfloor\frac{\eta}{2\phi^2}\right\rfloor \left(1+\frac{r(r+1)}{2}\right)}  \right)\nonumber\\
&&=1-\sum_{r=1}^{R}2^{r-1}
\Phi\left(-\sqrt{\lambda \left(2+r(r+1)\right)}\right)
\nonumber\\
&&= 1-\sum_{r=1}^{R}2^{r-1}
\Phi\left(-\sqrt{\left(\lambda-\frac{1}{4}+\frac{1}{4}\right)\left(2+r(r+1)\right)}\right)\nonumber\\
&&=1-\sum_{r=1}^{R}2^{r-1}
\Phi\left(-\sqrt{\left(\lambda-\frac{1}{4}\right)\left(2+r(r+1)\right)+\frac{1}{4}\left(2+r(r+1)\right)}\right).
\end{eqnarray}
Since $(\lambda-1/4)(2+r(r+1))\geq 4(\lambda-1/4)$ for $r\geq 1$, we can rewrite Equation (\ref{eq:thm3-3}) as follows
\begin{eqnarray}\label{eq:thm3-4}
&&1-\sum_{r=1}^{R}2^{r-1}
\Phi\left(-\sqrt{\left(\lambda-\frac{1}{4}\right)\left(2+r(r+1)\right)+\frac{1}{4}\left(2+r(r+1)\right)}\right)\nonumber\\
&&\ge 1-\sum_{r=1}^{R}2^{r-1}
\Phi\left(-\sqrt{4\left(\lambda-\frac{1}{4}\right)+\frac{1}{4}\left(2+r(r+1)\right)}\right)
\nonumber\\
&&\geq 1- \exp\left(-2(\lambda-\frac{1}{4})\right)
\sum_{r=1}^{\infty}2^{r-1}
\Phi\left(-\frac{\sqrt{2+r(r+1)}}{2}\right)
\nonumber\\
&&= 1- \exp\left(-2(\lambda-\frac{1}{4})\right)\left(\Phi\left(-1\right)+2\Phi\left(-\sqrt{2}\right)+\sum_{r=3}^{\infty}2^{r-1}
\Phi\left(-\frac{\sqrt{2+r(r+1)}}{2}\right)\right).
\end{eqnarray}
Notice that for $r\ge 3$, we have
\begin{eqnarray}\label{eq:thm3-5}
    2^r\Phi\left(-\frac{\sqrt{2+(r+1)(r+2)}}{2}\right)&&=2^r\Phi\left(-\sqrt{\frac{2+r(r+1)}{4}+\frac{r+1}{2}}\right)\nonumber\\
    &&\le 2^r\exp\left(-\frac{r+1}{4}\right)\Phi\left(-\frac{\sqrt{2+r\left(r+1\right)}}{2}\right)\nonumber\\
    &&\le\frac{2}{\exp\left(1\right)}2^{r-1}\Phi\left(-\frac{\sqrt{2+r\left(r+1\right)}}{2}\right),
\end{eqnarray}
where the first inequality follows from Lemma \ref{lemma5:normal-tail} and the second inequality holds because $2\exp(-(r+1)/4)\le 2/\exp(1)$ for $r\ge 3$. Plugging the result listed in Equation (\ref{eq:thm3-5}) into Equation (\ref{eq:thm3-4}), we have
\begin{eqnarray}\label{eq:thm3-6}
    &&1- \exp\left(-2(\lambda-\frac{1}{4})\right)\left(\Phi\left(-1\right)+2\Phi\left(-\sqrt{2}\right)+\sum_{r=3}^{\infty}2^{r-1}
\Phi\left(-\frac{\sqrt{2+r(r+1)}}{2}\right)\right)\nonumber\\
&&\ge 1- \exp\left(-2(\lambda-\frac{1}{4})\right)\left(\Phi\left(-1\right)+2\Phi\left(-\sqrt{2}\right)+4\Phi\left(-\frac{7}{2}\right)\sum_{r=3}^{\infty}\left(\frac{2}{\exp\left(1\right)}\right)^{r-3}\right)\nonumber\\
&&\ge 1- \exp\left(-2(\lambda-\frac{1}{4})\right)\left(\Phi\left(-1\right)+2\Phi\left(-\sqrt{2}\right)+\frac{4\Phi\left(-\frac{7}{2}\right)}{1-\frac{2}{\exp\left(1\right)}}\right)\nonumber\\
&&> 1-\frac{4}{5}\exp\left(-2\left(\lambda-\frac{1}{4}\right)\right),
\end{eqnarray}
where the last inequality holds because $\Phi(-1)+2\Phi(-\sqrt{2}) +4\Phi(-\sqrt{7/2})/(1-2/\exp(1))<0.781<4/5$. Since $\lambda\geq 1/4$, we can rewrite Equation (\ref{eq:thm3-6}) as follows,
\begin{eqnarray}\label{eq:thm3-7}
    1-\frac{4}{5}\exp\left(-2\left(\lambda-\frac{1}{4}\right)\right)\ge 1-\frac{\frac{4}{5}}{1+2\left(\lambda-\frac{1}{4}\right)}\ge 1-\frac{\frac{4}{5}}{\frac{4}{5}\left(1+\lambda\right)}\ge 1-\frac{1}{1+\lambda},
\end{eqnarray}
where the first inequality holds because $\exp(x)\ge 1+x$ for any real number $x$. Combining the results listed in Equations (\ref{eq:thm3-1}), (\ref{eq:thm3-2}), (\ref{eq:thm3-3}), (\ref{eq:thm3-4}), (\ref{eq:thm3-6}), and (\ref{eq:thm3-7}), we have
\begin{equation*}
    \mathrm{PCS}> 1-\frac{1}{1+\lambda}=\frac{\lambda}{1+\lambda}\ge\exp\left(-\frac{1}{\lambda}\right)> \exp\left(-\frac{8\phi^2\sigma^2_{upper}}{\eta\delta^2}\right),
\end{equation*}
where the last inequality holds because $\lfloor\eta/(2\phi^2)\rfloor>\eta/(4\phi^2)$. This concludes the proof.\Halmos
\end{proof}

Theorem~\ref{thm:3} establishes that the SR-FBKT procedure is sample-rate optimal. Specifically, for any fixed $\eta$ satisfying the condition in Theorem~\ref{thm:3}, setting $N\geq\eta k$ ensures that the PCS is bounded away from zero as $k$ increases. To quantify the improvement in the theoretical bound, recall that Theorem~2 of \citet{hong2022solving} gives the following lower bound on the PCS of the FBKT procedure for $N/k\geq\eta\geq 2\phi^2$:
\[
\exp\left(-\frac{4\phi^2\pi^2\sigma_{\mathrm{upper}}^2}
{3\eta\delta^2}\right).
\]
Since $8<4\pi^2/3$, the lower bound in Theorem~\ref{thm:3} is strictly
larger than the above bound under the same total sampling budget
and sample allocation rule whenever the conditions of Theorem~\ref{thm:3}
are satisfied.

%The result in Theorem~\ref{thm:3} shows that the SR-FBKT procedure is sample-rate optimal. Specifically, for any fixed $\eta$ satisfying the condition in the theorem, setting $N\geq \eta k$ ensures that the PCS is bounded away from zero as $k$ increases. It is worth noting that, under the same total sampling budget and sample allocation rule, the lower bound on the PCS given in Theorem~\ref{thm:3} is larger than that given in Theorem~2 of \citet{hong2022solving} for the FBKT procedure.

\section{Numerical Experiments} \label{sec5:numerical_experiments}
In this section, we first examine the sample-rate optimality of the SR-FPKT and SR-FBKT procedures under four configurations. We also compare their performance with that of existing KT-type procedures to assess the benefits of reusing historical samples. We then apply the proposed procedures to a neural architecture search (NAS) problem to further examine their performance. Throughout this section, we set the allowable PICS to $\alpha=0.05$ and the first-stage sample size to $n_0=20$ for all fixed-precision procedures. For all fixed-budget procedures, we set $\phi=2$. We conduct $1{,}000$ independent macro-replications of each experiment. Detailed experimental setups and results are provided in the Appendices \ref{apA} and \ref{apB}.

\section{Conclusion}
\label{sec6:conclusion}
In this paper, we have developed the SR-FPKT and SR-FBKT procedures for solving large-scale R\&S problems under the fixed-precision and fixed-budget formulations, respectively. The main idea is to improve the sampling efficiency of KT-type procedures by reusing historical samples throughout the selection process. To control the probability of eliminating the best alternative when historical samples are reused, we fix the tournament bracket in advance and consider all potential opponents of the best alternative in each round. We show that both procedures preserve sample-rate optimality and establish tighter theoretical performance bounds than those obtained for the FPKT and FBKT procedures. Our numerical experiments, including an application to a NAS problem, further demonstrate that reusing historical samples can reduce the average total sample size under the fixed-precision formulation and improve the PCS under the fixed-budget formulation. Although our theoretical analysis focuses on the PCS, we believe
that all the analytical techniques developed in this paper are
also applicable to the analysis of the probability of good
selection (PGS). We leave the establishment of PGS guarantees
for both procedures to future work.
\bibliographystyle{informs2014} % outcomment this and next line in Case 1
\bibliography{reference} % if more than one, comma separated

\clearpage
\par
\normalfont
\begin{APPENDICES}
\section{The Normal-Distribution Sampling Problem}\label{apA}
In this section, we first examine whether the expected total sample size of the SR-FPKT procedure grows linearly in $k$ while its PCS remains at or above the prescribed level $1-\alpha = 0.95$. We then set the total sampling budget to $N=100k$ and examine whether the PCS of the SR-FBKT procedure remains bounded away from zero as $k$ increases. For comparison, we also consider the FPKT procedure under the fixed-precision formulation and the FBKT procedure with and without seeding under the fixed-budget formulation.

We consider four configurations of means and variances. In each configuration, we set $k=2^\ell$ for $\ell=2,3,\dots,14$. For each alternative $i$, we generate i.i.d.\ normal samples with mean $\mu_i$ and variance $\sigma_i^2$. In all four configurations, alternative $k$ is the unique best alternative with $\mu_k=0.1$. We specify the four configurations as follows.

\begin{itemize}
    \item \text{Slippage configuration with a common variance (SC-CV).}\\
    \makebox[\linewidth][c]{$\mu_i=0$ for $i=1,\dots,k-1$ 
    and $\sigma_i^2=1$ for $i=1,\dots,k$.}

    \item \text{Equally spaced means with a common variance (EM-CV).}\\
    \makebox[\linewidth][c]{$\mu_i=-0.3(k-i)/k$ for $i=1,\dots,k-1$ 
    and $\sigma_i^2=1$ for $i=1,\dots,k$.}

    \item \text{Equally spaced means with increasing variances (EM-IV).}\\
    \makebox[\linewidth][c]{$\mu_i=-0.3(k-i)/k$ for $i=1,\dots,k-1$ 
    and $\sigma_i^2=1+(k-i)/k$ for $i=1,\dots,k$.}

    \item \text{Equally spaced means with decreasing variances (EM-DV).}\\
    \makebox[\linewidth][c]{$\mu_i=-0.3(k-i)/k$ for $i=1,\dots,k-1$ 
    and $\sigma_i^2=2-(k-i)/k$ for $i=1,\dots,k$.}
\end{itemize}
\subsection{The sample-rate optimality of SR-FPKT Procedure}
In all configurations, we set $\delta=0.1$ for both the FPKT and the SR-FPKT procedures. In Figure~\ref{fig2:sample_size}, we plot the average sample size per alternative against $k$ for both procedures under each configuration based on $1{,}000$ independent macro-replications. 
\begin{figure}
    \centering
    \includegraphics[width=1\linewidth]{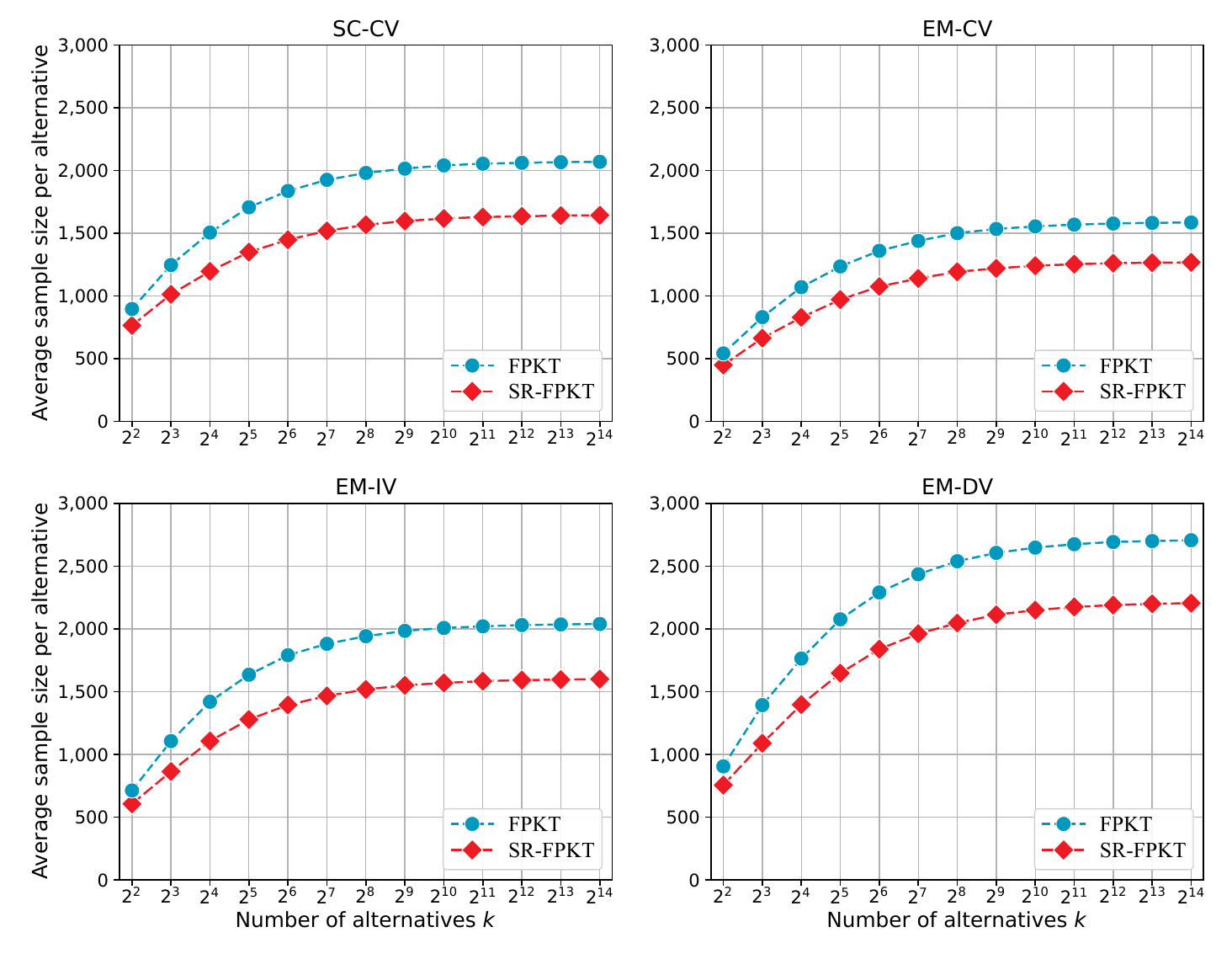}
    \caption{Average sample size per alternative for the FPKT and SR-FPKT procedures under the four configurations}
    \label{fig2:sample_size}
\end{figure}

Based on the results reported in Figure~\ref{fig2:sample_size}, we have two findings. First, under each of the four configurations, the average sample size per alternative for the SR-FPKT procedure appears to approach a constant as $k$ increases. This shows that the average total sample size grows linearly in $k$. It is consistent with our theoretical result that the SR-FPKT procedure is sample-rate optimal. Second, under all four configurations, the SR-FPKT procedure requires fewer samples per alternative on average than the FPKT procedure for all $k$ considered. This suggests that reusing historical samples can reduce the total sample size while achieving the prescribed PCS.
\subsection{The sample-rate optimality of SR-FBKT Procedure}
In this experiment, we set the total sampling budget to $N=100k$ for all three procedures. For the FBKT procedure with seeding, we allocate $9k$ samples to seeding and the remaining $91k$ samples to the subsequent rounds, as in \cite{hong2022solving}. We plot the estimated PCS against $k$ for all three procedures under each of the four configurations in Figure~\ref{fig3:PCS}. Each estimate is based on $1{,}000$ independent macro-replications.

\begin{figure}
    \centering
    \includegraphics[width=1\linewidth]{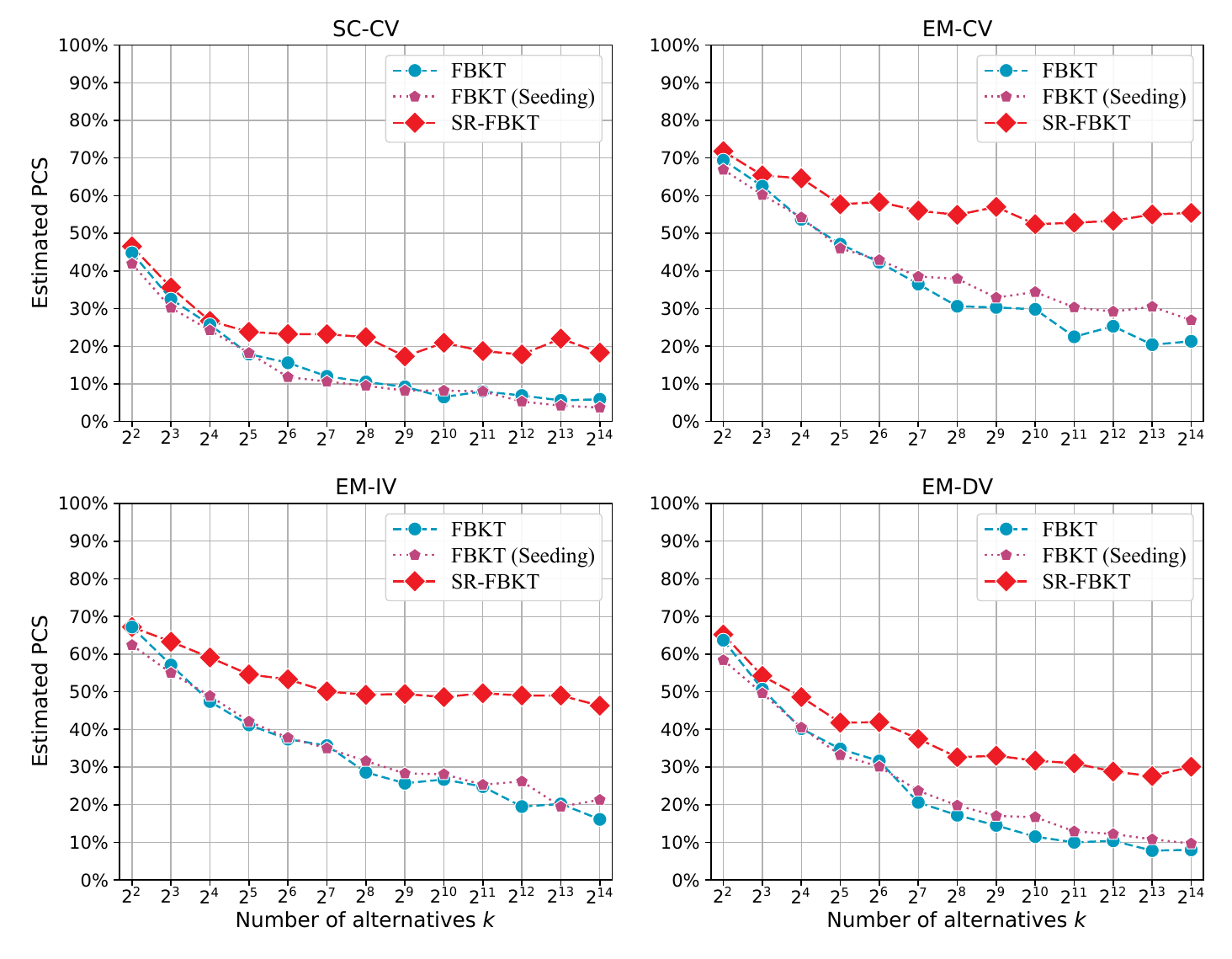}
    \caption{Estimated PCS of the three fixed-budget procedures under the four configurations with $N = 100k$.}
    \label{fig3:PCS}
\end{figure}
We highlight the main findings from Figure~\ref{fig3:PCS}. First, under each of the four configurations, the estimated PCS of the SR-FBKT procedure remains above a nonzero level as $k$ increases. It is consistent with our analysis that the SR-FBKT procedure is sample-rate optimal. Second, the estimated PCS of the SR-FBKT procedure is higher than that of the FBKT procedure with and without seeding in all configurations. This suggests that, under the same sampling budget, using historical samples to determine the winner of each match can yield a higher PCS than using them only to pair the alternatives.
\section{The Neural Architecture Search Problem}\label{apB}
In this section, we apply the proposed procedures to a NAS problem. Specifically, we consider the $k=15{,}625$ candidate architectures in the topology search space of NATS-Bench \citep{dong2021nats} for image classification on CIFAR-100. For each architecture, we use the model trained for $200$ epochs with random seed $777$ and keep its parameters fixed throughout the selection process. Following the data split in NATS-Bench, the validation and test sets each contain $5{,}000$ images. Our goal is to select the architecture with the highest classification accuracy on the validation set. Once an architecture is selected, we evaluate its classification accuracy on the test set.

In the NAS problem, we regard each architecture as an alternative. Since evaluating all $k$ alternatives on the entire validation set is computationally expensive, we estimate their classification accuracies by random sampling. Specifically, to generate a sample from alternative $i$, we randomly draw $50$ images with replacement from the validation set and compute the classification accuracy of alternative $i$ on these images.  

Notice that the classification accuracies of the five best architectures on the validation set are very close, ranging from $0.7324$ to $0.7370$. Thus, it is difficult to distinguish among these architectures by random sampling within a reasonable amount of time. To account for this difficulty, we also consider the probability of good selection (PGS) to evaluate the R\&S procedures. The PGS is the probability of selecting a good alternative whose mean is within $\delta$ of that of the best alternative. In this experiment, we set $\delta=0.005$. With this choice of $\delta$, a good selection occurs if and only if one of the five best architectures is selected. Under the fixed-precision formulation, we apply the FPKT and SR-FPKT procedures with the IZ parameter $\delta=0.005$. Notice that Assumption~\ref{assumption1:IZ} does not hold for this choice of $\delta$, since the difference between the two highest classification accuracies is only $0.0002$. Under the fixed-budget formulation, we apply the FBKT procedure with and without seeding and the SR-FBKT procedure with a total sampling budget of $N=30k=468{,}750$. For the FBKT procedure with seeding, we allocate $3k$ samples to seeding, i.e., $3$ samples from each alternative. The experimental results are reported in Table~\ref{tab:nas-results}. 

\begin{table}[!htbp]
    \centering
    \caption{Numerical results for the NAS problem with $\delta=0.005$.}
    \label{tab:nas-results}
    \small
    \setlength{\tabcolsep}{4pt}
    \renewcommand{\arraystretch}{1.15}
    \begin{tabular*}{\linewidth}{@{\extracolsep{\fill}}llrcc@{}}
        \toprule
        Formulation & Procedure & PCS &
        \shortstack[c]{Average test accuracy} &
        \shortstack[c]{Average total sample size} \\
        \midrule
        \multirow{2}{*}{Fixed precision}
            & FPKT     & 1.000 & $73.539\%$ & $1.537\times 10^7$ \\
            & SR-FPKT  & 1.000 & $73.553\%$ & $1.386\times 10^7$ \\
        \midrule
        \multirow{3}{*}{Fixed budget}
            & FBKT           & 0.734 & $73.181\%$ & \textemdash \\
            & FBKT (Seeding)  & 0.809 & $73.246\%$ & \textemdash \\
            & SR-FBKT        & 0.959 & $73.406\%$ & \textemdash \\
        \bottomrule
    \end{tabular*}
    \par\smallskip
    \begin{minipage}{\linewidth}
        \footnotesize
        \textit{Note.} A dash indicates that the average total sample size is not reported. The sampling budget is $N=468{,}750$ for each fixed-budget procedure.
    \end{minipage}
\end{table}

Under the fixed-precision formulation, both the FPKT and SR-FPKT procedures make a good selection in all $1{,}000$ macro-replications. Compared with the FPKT procedure, the SR-FPKT procedure reduces the average total sample size by $9.8\%$. The architectures selected by the SR-FPKT procedure also have a slightly higher average test accuracy than those selected by the FPKT procedure. Under the fixed-budget formulation, we observe that seeding improves the estimated PGS of the FBKT procedure. Compared with the FBKT procedure with seeding, the SR-FBKT procedure increases the estimated PGS from $0.809$ to $0.959$. Moreover, among the three fixed-budget procedures, the SR-FBKT procedure yields the highest average test accuracy of $73.406\%$.
\end{APPENDICES}
\end{document}